\documentclass[11pt,a4paper]{article}
\usepackage[margin=1in]{geometry}
\usepackage[T1]{fontenc}
\usepackage{amsmath,amsthm,mathtools}
\usepackage{newtxtext,newtxmath}
\usepackage[expansion=false]{microtype}
\usepackage{xcolor,needspace}
\definecolor{ink}{HTML}{174B6C}
\usepackage[colorlinks=true,linkcolor=ink,citecolor=ink,urlcolor=ink,
            pdfdisplaydoctitle=true,bookmarksnumbered=true]{hyperref}
\usepackage{bookmark}
\newcommand{\papertitle}{A Complete Characterization of\texorpdfstring{\\}{ }Polynomial Testability for Induced \texorpdfstring{$H$}{H}-Freeness}
\newcommand{\paperauthors}{Yuichi Yoshida}
\hypersetup{pdftitle={\papertitle},pdfauthor={\paperauthors},
  pdfkeywords={property testing, induced removal lemma, induced four-cycle, dense graphs}}
\newtheorem{theorem}{Theorem}[section]
\newtheorem{lemma}[theorem]{Lemma}
\newcommand{\eps}{\varepsilon}
\newcommand{\E}{\mathbb E}
\newcommand{\D}{\mathcal D}
\newcommand{\cP}{\mathcal P}
\newcommand{\cF}{\mathcal F}
\newcommand{\opt}{\operatorname{opt}}
\newcommand{\rv}[1]{\boldsymbol{#1}}
\newcommand{\ind}{\mathbf 1}
\newcommand{\adj}{\sim}
\newcommand{\miss}{\nsim}
\newcommand{\cfree}{induced $C_4$-free}
\newcommand{\doi}[2]{\href{https://doi.org/#1}{#2}}
\newcommand{\arxiv}[1]{\href{https://arxiv.org/abs/#1}{arXiv:#1}}
\title{\papertitle}
\author{\paperauthors\thanks{Supported by JSPS KAKENHI Grant Numbers 22H05001 and 25K24465.}\\
  \normalsize National Institute of Informatics\\
  \small\href{mailto:yyoshida@nii.ac.jp}{\texttt{yyoshida@nii.ac.jp}}}
\date{}
\makeatletter
\renewcommand{\@maketitle}{%
  \centering
  {\LARGE\bfseries \@title\par}
  \smallskip
  {\large \@author\par}}
\makeatother
\begin{document}
\maketitle

\begin{abstract}
Let $H$ be a graph on at least two vertices. We show that induced $H$-freeness
can be tested with $\operatorname{poly}(1/\eps)$ queries in the dense graph model
if and only if both $H$ and its complement are bipartite. This characterization
holds for one-sided and two-sided error alike.
Polynomial testability was previously open only for the four-cycle $C_4$
and its complement $2K_2$. We give one-sided testers with polynomial query
complexity for both.
\end{abstract}

\section{Introduction}\label{sec:intro}

Fix a graph $H$ on at least two vertices. An $n$-vertex graph $G$ is
\emph{induced $H$-free} if no set $U\subseteq V(G)$ induces a subgraph
$G[U]$ isomorphic to $H$. In the \emph{dense graph model}, the \emph{query complexity}
of testing induced $H$-freeness is bounded by a function of $H$ and the
\emph{proximity parameter} $\eps$ alone~\cite{AFKS}. For which $H$ do
$\operatorname{poly}(1/\eps)$ queries suffice?

All graphs are finite, simple, and undirected. Write $d_H(G)$ for the minimum
number of edge additions and deletions needed to make $G$ induced $H$-free.
We say that $G$ is \emph{$\eps$-far} from induced $H$-freeness if $d_H(G)\ge\eps n^2$.
Given $n$ and $0<\eps<1$, a \emph{tester} may query the adjacency of any pair of
distinct vertices of $G$. It must accept induced $H$-free graphs and reject
graphs that are $\eps$-far from induced $H$-freeness, each with probability
at least $2/3$. We allow \emph{two-sided error} unless we specify a
\emph{one-sided tester}, which must always accept induced $H$-free graphs.
A \emph{nonadaptive tester} chooses all queries before seeing any answers.
For \emph{polynomial testability} we may restrict attention to nonadaptive testers.
Indeed, Goldreich and Trevisan~\cite{GT} showed how to convert any $q$-query
tester into one that queries all pairs among $O(q)$ uniformly sampled vertices,
preserving one-sided error.

To see why the number of queries can be independent of $n$, consider the
\emph{induced removal lemma} of Alon, Fischer, Krivelevich, and Szegedy~\cite{AFKS}.
If $G$ is $\eps$-far from
induced $H$-freeness, a uniformly random set of $|V(H)|$ vertices
induces $H$ with probability at least a constant $\rho>0$ depending only on $H$ and $\eps$.
Thus a one-sided tester can sample $O(1/\rho)$ such sets independently,
query all pairs in each, and reject if any set induces $H$. For general $H$, however, the upper bound
of Conlon and Fox~\cite{CF} on $1/\rho$ is a \emph{tower of twos} of height
polynomial in $1/\eps$.

When can we do better? For \emph{ordinary $H$-freeness}, Alon~\cite{Alon}
proved that a polynomial one-sided tester exists exactly when $H$ is
\emph{bipartite}. An \emph{ordinary copy} of $H$ need only preserve edges,
whereas an \emph{induced copy} must also preserve nonedges.
Thus a set induces $H$ in $G$ exactly when it induces the \emph{complement}
$\overline H$ in $\overline G$. Complementation preserves \emph{edit distance}
and simply reverses each query answer. This symmetry suggests applying
Alon's criterion to both $H$ and $\overline H$. The following theorem shows
that requiring both graphs to be bipartite gives the exact answer, even
for two-sided error.

\begin{theorem}[Classification]\label{thm:classification}
Let $H$ be a graph on at least two vertices. The following are equivalent.
\begin{enumerate}
\setlength{\itemsep}{1pt}
\item Both $H$ and $\overline H$ are bipartite.
\item Induced $H$-freeness has a nonadaptive one-sided tester with a polynomial query bound.
\item Induced $H$-freeness has a two-sided tester with a polynomial query bound.
\end{enumerate}
If the first condition fails, every tester requires
$(1/\eps)^{\Omega_H(\log(1/\eps))}$ queries in the worst case.
\end{theorem}

The classification extends to \emph{distance estimation}. If $H$ and
$\overline H$ are bipartite, the one-sided tester in Theorem~\ref{thm:classification}
and the result of Carenini and Seth~\cite[Theorem~2]{CS} allow us to
estimate $d_H(G)/n^2$ to within additive error $\eps$ with probability
at least $2/3$ using $\operatorname{poly}(1/\eps)$ queries. Conversely,
given such an estimator, we obtain a two-sided tester by running it with
accuracy $\eps/3$ and rejecting if the estimate exceeds $\eps/2$.

To see which testers we need, suppose both $H$ and $\overline H$ are
bipartite. A bipartition of $H$ gives
two \emph{independent sets}, each containing no edge, while a bipartition of
$\overline H$ gives two \emph{cliques} in $H$, each consisting of pairwise
adjacent vertices. Since a clique and an independent set share at most one
vertex, the four intersections account for at most four vertices in all.

If $H$ has four vertices, the two cliques in the partition each have size
two, giving two disjoint edges, denoted by $2K_2$. Since all edges must go
between the two independent sets, at most two more edges are possible. Adding one gives a path on four
vertices, and adding both gives the \emph{four-cycle} $C_4$. Its complement
$\overline{C_4}=2K_2$ consists of the two diagonals of the cycle. On three
vertices, neither $H$ nor $\overline H$ can be a triangle, so $H$ has one
or two edges. On two vertices, both possibilities qualify. Writing $P_k$
for the path on $k$ vertices, we obtain the following list up to isomorphism.
\[
       P_2,\quad\overline{P_2},\quad P_3,\quad\overline{P_3},
       \quad P_4,\quad C_4,\quad\overline{C_4}=2K_2 .
\]
\paragraph{Testing Induced $C_4$-Freeness.}
For every $H$ outside the list, Alon and Shapira~\cite{AS} proved the lower
bound in Theorem~\ref{thm:classification} even for two-sided error. Thus we need only
give polynomial testers for the seven graphs on the list. For $P_2$,
sampling $O(1/\eps)$ random pairs suffices. Alon and Shapira~\cite{AS} and
Alon and Fox~\cite{AF} gave polynomial testers for induced $P_3$-freeness
and induced $P_4$-freeness, respectively. Taking complements leaves only $C_4$ and $2K_2$.
Since $\overline{C_4}=2K_2$, a polynomial tester for induced $C_4$-freeness
would complete the classification.

How many induced four-cycles must $G$ contain if $d_{C_4}(G)\ge\eps n^2$?
Gishboliner and Shapira~\cite{GS} proved a lower bound of
$2^{-(1/\eps)^{O(1)}}n^4$, which still gives only an exponential query
bound for the sampling tester. To obtain the polynomial query bound
conjectured in~\cite[Conjecture~3.6]{survey}, it suffices that four
uniformly chosen vertices induce a four-cycle with probability at least
$\eps^{O(1)}$. We establish this by proving the following lower bound
of $\eps^{O(1)}n^4$ conjectured by Gishboliner and Shapira~\cite{GS}.

\begin{theorem}[Induced four-cycle removal]\label{thm:removal}
Let $T(G)$ be the number of unordered four-element sets inducing a $C_4$ in an
$n$-vertex graph $G$. There are absolute constants $c,b>0$ such that for every
$0<\eps<1$,
\[
           d_{C_4}(G)\ge\eps n^2
             \quad\Longrightarrow\quad T(G)\ge c\eps^b n^4 .
\]
\end{theorem}

\begin{proof}[Proof of Theorem~\ref{thm:classification} using Theorem~\ref{thm:removal}]
To test induced $C_4$-freeness, we accept if $n<4$. Otherwise, if
$d_{C_4}(G)\ge\eps n^2$, a uniformly random four-element set induces a
four-cycle with probability $T(G)/\binom n4\ge 24c\eps^b$.
To bound the probability of missing all copies by $1/3$, we draw
$\lceil\log(3)/(24c\eps^b)\rceil$ such sets independently, query the six
pairs in each, and reject exactly when some set induces a four-cycle.
The tester always accepts an \cfree{} input and makes $O(\eps^{-b})$ nonadaptive
queries. Running the tester on $\overline G$ tests induced $2K_2$-freeness
with the same query complexity and error guarantees.
The tests for $P_2$, $P_3$, and $P_4$~\cite{AS,AF} are also nonadaptive and
one-sided, so taking complements covers the entire list. For all other $H$,
the lower bound of Alon and Shapira~\cite{AS} applies.
\end{proof}

\paragraph{Related Work.}
Gishboliner and Shapira~\cite[Problem~3.14]{survey} ask which finite families
$\cF$ of graphs admit a polynomial tester for \emph{induced $\cF$-freeness},
the property of containing no induced copy of any member of $\cF$.
They showed that a polynomial one-sided tester requires $\cF$ to contain
a bipartite graph and a graph whose complement is bipartite~\cite{GSfamilies}.
By Theorem~\ref{thm:classification}, these two conditions suffice for a
single forbidden graph. For two forbidden graphs, however, Gishboliner and
Shapira~\cite{GSfamilies} exhibited a family satisfying both conditions
yet admitting no polynomial one-sided tester. They also proved that the
two conditions suffice if $\cF$ contains a \emph{split graph}, one whose
vertices can be partitioned into a clique and an independent set. For $\cF=\{H\}$,
the extra assumption excludes precisely $C_4$ and $2K_2$ from our list.

Forbidding all induced cycles of length at least four gives the related
property of \emph{chordality}. Gishboliner and Shapira~\cite{GS} obtained
exponential query bounds for both chordality and induced $C_4$-freeness
and conjectured polynomial bounds for both. For chordality, de Joannis
de Verclos~\cite{dV} gave a polynomial tester. A chordality tester, however,
can reject on finding an induced five-cycle, which by itself is \cfree{}.
For other models, Gishboliner~\cite{G} characterized which single forbidden
patterns admit a polynomial induced removal lemma in digraphs and in
complete graphs with $k\ge 3$ available edge colors.

More generally, allowing infinite families of forbidden induced subgraphs gives exactly
the \emph{hereditary} graph properties, those closed under taking induced
subgraphs. Alon and Shapira~\cite{hereditary} proved that every hereditary
property has a one-sided tester with a query bound independent of $n$.
For one-sided testers that are not given $n$, Carenini, Seth, and
Yoshida~\cite{CSY} characterized the query complexity up to polynomial
factors using \emph{ordered containers}. Their criterion concerns the
structure of all sufficiently large graphs $G$ that are $\eps$-far from
the property. Roughly, for each $U\subseteq V(G)$ such that $G[U]$ has
the property, a short ordered list of vertices from $U$ specifies a set
$C\supseteq U$ that omits a positive fraction of $V(G)$. For finite $\cF$,
however, we would like to decide polynomial testability from $\cF$
alone, as Theorem~\ref{thm:classification} does for $\cF=\{H\}$.

\paragraph{Organization.}
Section~\ref{sec:general} reduces Theorem~\ref{thm:removal} to bounding
how much the minimum repair cost can drop when we sample from one
clique. Section~\ref{sec:clique} describes which neighborhoods we can
assign independently to the vertices of a clique. Section~\ref{sec:effect}
uses this description to compare the minimum costs before and after sampling.

\section{From Induced Four-Cycle Removal to Sampling One Clique}\label{sec:general}

A \emph{repair} is a set of edits making a graph \cfree{}. Its \emph{cost}
is the number of edits. To prove Theorem~\ref{thm:removal}, we seek a cheap
repair when only a small fraction of the four-element sets induce a
four-cycle. There may still be far more induced four-cycles than the
$\eps n^2$ edits we can afford.

A sufficiently small random sample, however, is likely to contain
\emph{no} induced four-cycle. Its repair cost is then zero. Can we still
sample enough vertices for a low expected cost on the sample to imply
a cheap repair of the whole graph? We first reduce to graphs partitioned
into a few large cliques so that we can compare costs one clique at a time.

\subsection{Reduction to Large Cliques}\label{sec:reduction}

A graph $G$ need not admit a partition into a few large cliques.
For example, each \emph{isolated vertex} needs its own part. Yet isolated
vertices lie on no cycle, so we can set them aside when repairing $G$.

We therefore seek $U\subseteq V(G)$ such that adding a few edges to
$G[U]$ gives a graph $J$ with the desired clique partition $\mathcal X$.
If we add $t$ edges, then $T(J)\le T(G)+tn^2$, since each added edge
can create at most $n^2$ induced four-cycles. We need $\mathcal X$ only
in the proof, since the tester samples four-element sets directly from
$V(G)$.

We also require $Y \coloneqq V(G)\setminus U$ to span few edges so that
we can make $Y$ independent cheaply. Many edges may still join $U$ to $Y$.
When $T(G)$ is sufficiently small, the following lemma gives us such a
partition and shows that if $J$ can be repaired cheaply, then so can $G$.
We use a partition lemma of Gishboliner and Shapira~\cite{GS} and
adapt their argument for handling the independent set.

\Needspace{10\baselineskip}
\begin{lemma}[Reduction to large cliques]\label{lem:reduction}
There is an absolute constant $B\ge 1$ with the following property.
Let $0<\gamma\le\alpha\le 1/2$ and let $G$ be an $n$-vertex graph with
$T(G)<(\alpha\gamma)^B n^4$. Then some $U\subseteq V(G)$ has a partition
$\mathcal X \coloneqq \{X_1,\ldots,X_K\}$ such that completing each $X_i$ to a
clique in $G[U]$ gives a graph $J$ satisfying
\[
       |X_i|\ge \alpha^3 n/10\quad (1\le i\le K),\qquad
       K\le 10\alpha^{-3},\qquad T(J)\le\gamma n^4.
\]
Moreover, if $d_{C_4}(J)\le\alpha n^2$, then $d_{C_4}(G)=O(\alpha^{1/4}n^2)$.
\end{lemma}

\begin{proof}
By Gishboliner and Shapira~\cite[Lemma~3.6]{GS}, for a sufficiently
large absolute constant $B$, either $T(G)\ge(\alpha\gamma)^B n^4$
or $V(G)$ has a partition into $X_1,\ldots,X_K,Y$ with the following
properties. Each $X_i$ has at least $\alpha^3 n/10$ vertices and is
missing at most $\gamma\binom{|X_i|}{2}$ edges, while $Y$ spans fewer
than $\alpha n^2$ edges. Our hypothesis on $T(G)$ gives us this partition.

Set $U \coloneqq V(G)\setminus Y$. The sets $X_i$ are disjoint, so $K\le 10\alpha^{-3}$.
Adding at most $\gamma\sum_i\binom{|X_i|}{2}\le\gamma n^2/2$ edges to $G[U]$
gives $J$ with clique partition $\mathcal X$.
Since each addition affects at most $n^2$ four-element sets,
\[
          T(J)\le T(G)+\gamma n^4/2\le\gamma n^4,
\]
where we used $(\alpha\gamma)^B\le\alpha\gamma\le\gamma/2$.

Suppose $d_{C_4}(J)\le\alpha n^2$. If $T(G)=0$, then $G$ needs no edits.
Otherwise $1\le T(G)<(\alpha\gamma)^B n^4\le\alpha^2 n^4$, so $\alpha n^2>1$.
Starting with $G$, complete the cliques on $U$, repair $J$, and make $Y$
independent by deleting its internal edges. Call the resulting graph $G'$.
Since $\gamma\le\alpha$, these edits cost $O(\alpha n^2)$ in total and
hence $T(G')\le T(G)+O(\alpha n^4)=O(\alpha n^4)$.

Following the proof of~\cite[Lemma~4.1]{GS}, we delete edges between
$U$ and $Y$ so that the neighbors of each $y\in Y$ form a clique.
Then no induced four-cycle can meet $Y$, and $G'[U]$ is already \cfree{}.
To bound the cost, let $p_y$ be the number of nonedges among the neighbors
of $y$ in $G'$. For each nonedge $uv$ of $G'[U]$, let $t_{uv}$ be the
number of common neighbors of $u,v$ in $Y$. Since $Y$ is independent,
each pair of these common neighbors gives an induced four-cycle with
$u,v$. Each such cycle determines its pair $uv$ in $U$, so
$\sum_{uv}\binom{t_{uv}}{2}\le T(G')$, summing over unordered nonedges
of $G'[U]$. To account for pairs with $t_{uv}=1$, we use
$t\le 1+\sqrt{2\binom{t}{2}}$ before applying Cauchy--Schwarz. This gives
\[
  \sum_{y\in Y}p_y=\sum_{uv}t_{uv}
  \le \binom{|U|}{2}+|U|\sqrt{T(G')}
  =O(\sqrt{\alpha}\,n^3),
\]
where the last step uses $\alpha n^2>1$ and $T(G')=O(\alpha n^4)$.

For each $y\in Y$, choose a maximal matching of nonedges among its
neighbors in $G'$ and let $k_y$ be its size. Between any two matched
pairs there is another nonedge, since otherwise their four vertices
would induce a four-cycle in $G'[U]$. Thus $p_y\ge k_y+\binom{k_y}{2}$.
Delete the edges from each $y$ to the endpoints of its matching.
By maximality, the remaining neighbors of $y$ form a clique.
The total number of deletions is
\[
  2\sum_{y\in Y}k_y\le 2\sqrt{2|Y|\sum_{y\in Y}p_y}
  =O(\alpha^{1/4}n^2).
\]
Including the earlier $O(\alpha n^2)$ edits proves the claim.
\end{proof}

\Needspace{10\baselineskip}
\subsection{Sampling from Each Clique}\label{sec:sampling}

To apply the last part of Lemma~\ref{lem:reduction}, we need to show that
$d_{C_4}(J)\le\alpha n^2$. We first ask how likely a sample from $J$ is
to need any edits at all.

Let $J$ have $N\le n$ vertices partitioned into nonempty cliques
$X_1,\ldots,X_K$ with $K\ge 1$. From each $X_i$ draw a sample $\rv{S}_i$
of $m$ vertices uniformly with replacement. All draws are independent.
We use bold for random variables and ordinary type for their realizations.
Repeated draws give distinct vertices. Two distinct vertices are adjacent
exactly when they represent equal or adjacent vertices of $J$.

Let $p$ be the probability that the combined sample contains an induced
four-cycle. Each such cycle comes from one in $J$, since two copies of a
vertex are adjacent with identical neighbors elsewhere and cannot both
lie on the cycle. Suppose $|X_i|\ge hn$ for all $i$, where $h>0$.
Each induced four-cycle in $J$ has at most $m^4$ assignments to distinct
positions in the corresponding samples. Each assignment has probability
at most $(hn)^{-4}$, so a union bound gives $p\le T(J)(m/(hn))^4$.

Thus if $T(J)\le\gamma n^4$, the sample needs \emph{no edits} with probability
at least $1-\gamma(m/h)^4$. For $h=\alpha^3/10$ as in Lemma~\ref{lem:reduction},
this probability is close to one even for $m$ polynomial in $1/\alpha$,
provided $\gamma$ is a sufficiently high power of $\alpha$.
The challenge is to bound how much the minimum repair cost can drop
in expectation when we sample.

How should we compare costs on graphs of different sizes? Consider four
cliques $X,A,B,C$ of sizes $s,t,t,t$ with $s\gg t>1$. Join consecutive
cliques in this cyclic order completely and leave opposite cliques
nonadjacent. Keeping just one vertex of $X$ makes deleting its $t$ edges
to $A$ cheaper than adding all $t^2$ edges between $A$ and $C$. Both
repairs work, but deleting all edges between $X$ and $A$ costs $st$.

If the retained vertex represents all $s$ vertices of $X$, we should
charge $s$ per incident edit. Now leaving $A,B,C$ unchanged costs at
least $st$. Fewer than $t$ incident edits leave a neighbor in each of
$A,C$ and a nonneighbor in $B$, giving an induced four-cycle.

We replace $X_i$ by $\rv{S}_i$ in order of increasing $i$, keeping the
weight of each part unchanged. After step $i$ the parts are
$S_1,\ldots,S_i,X_{i+1},\ldots,X_K$. Divide the \emph{weight}
$w_j\coloneqq |X_j|/N$ of part $j$ equally among its current vertices.
We allow only edits between parts, each costing the product of the endpoint
weights. At each step $i$ we minimize the repair cost afresh, starting
from the adjacencies inherited from $J$. Write $\rv{\opt}_i$ for this minimum,
with $\opt_0$ the cost on $J$ and $\rv{\opt}_K$ the cost on the combined sample.

The sample needs no repair with probability $1-p$, and deleting all
edges between parts costs at most one. Hence $\E\,\rv{\opt}_K\le p$.
It remains to bound the expected drop $\opt_0-\E\,\rv{\opt}_K$.

A repair attaining $\opt_0$ gives a repair of the sample by applying
each edit to all copies of the pair. Each edited pair contributes $1/N^2$ in expectation,
since the copies of each endpoint have expected total weight $1/N$ and
the two parts are sampled independently. Thus $\E\,\rv{\opt}_K\le\opt_0$.

How much can we save by choosing the repair \emph{after} seeing the sample?
To keep the total expected saving within $O(\delta)$, we bound the drop
at each step in proportion to the weight of the clique being sampled.
We prove the following lemma in Sections~\ref{sec:clique} and~\ref{sec:effect}.

\Needspace{6\baselineskip}
\begin{lemma}[Sampling one clique]\label{lem:sampling}
Let $0<\delta<1$, $K\le 100\delta^{-2}$, and $m=\lceil\delta^{-20}\rceil$.
There is an absolute constant $C$ such that for every $1\le i\le K$,
\[
             \E[\rv{\opt}_{i-1}-\rv{\opt}_i]\le C\delta w_i .
\]
\end{lemma}

Summing Lemma~\ref{lem:sampling} gives
$\opt_0-\E\,\rv{\opt}_K\le C\delta\sum_i w_i=C\delta$.
Each edit in $J$ costs $1/N^2$, and $d_{C_4}(J)$ also allows edits
within parts. Hence
\begin{equation}\label{eq:sample-cycle}
 \frac{d_{C_4}(J)}{N^2}-C\delta
 \ \le\ \opt_0-C\delta
 \ \le\ \E\,\rv{\opt}_K
 \ \le\ p
 \ \le\ T(J)\left(\frac{m}{hn}\right)^4 .
\end{equation}

\Needspace{8\baselineskip}
\subsection{Proof of the Removal Theorem}\label{sec:conclusion}

By~\eqref{eq:sample-cycle}, $T(J)\le\delta(h/m)^4n^4$ suffices for $p\le\delta$.
The bounds on $K$ and $|X_i|$ in Lemma~\ref{lem:reduction} are independent of $\gamma$,
so we can fix $h$ and $m$ first, then set $\gamma=\delta(h/m)^4$ in the hypothesis on $T(G)$.

\begin{proof}[Proof of Theorem~\ref{thm:removal}]
For sufficiently small $\alpha>0$, set
\[
     h \coloneqq \alpha^3/10,\qquad \delta \coloneqq \alpha^{3/2},\qquad
     m \coloneqq \lceil\delta^{-20}\rceil,\qquad \gamma \coloneqq \delta(h/m)^4.
\]
Suppose $T(G)<(\alpha\gamma)^B n^4$, where $B$ is the constant in
Lemma~\ref{lem:reduction}. Since $\gamma\le\delta\le\alpha$, the lemma
gives a graph $J$ on $U\subseteq V(G)$ with $T(J)\le\gamma n^4$ and a clique
partition $\mathcal X \coloneqq \{X_1,\ldots,X_K\}$ with $K\le 1/h$ and $|X_i|\ge hn$ for all $i$.

If $U=\varnothing$, then $d_{C_4}(J)=0$. Otherwise, put $N \coloneqq |U|$.
Since $K\le 1/h=10\delta^{-2}$, \eqref{eq:sample-cycle} gives
\[
  \frac{d_{C_4}(J)}{N^2}
  \le \opt_0 \le \E\,\rv{\opt}_K+C\delta
  \le \gamma\left(\frac{m}{h}\right)^4+C\delta
  = (1+C)\delta.
\]
Thus $d_{C_4}(J)\le (1+C)\alpha^{3/2}n^2\le\alpha n^2$
for sufficiently small $\alpha$.

Lemma~\ref{lem:reduction} now gives $d_{C_4}(G)=O(\alpha^{1/4}n^2)$.
Taking $\alpha \coloneqq a\eps^4$ for a sufficiently small absolute constant $a>0$
makes this cost less than $\eps n^2$. Consequently, if $d_{C_4}(G)\ge\eps n^2$,
then $T(G)\ge(\alpha\gamma)^B n^4$. Since $1/\gamma=\delta^{-1}(m/h)^4$
is polynomially bounded in $1/\alpha$, we obtain $T(G)\ge c\eps^b n^4$
for absolute constants $c,b>0$.
\end{proof}

\Needspace{9\baselineskip}
\section{Allowed Neighborhoods for a Clique}\label{sec:clique}

To prove Lemma~\ref{lem:sampling}, we seek a way to minimize the edit
cost separately at each vertex of the clique without creating an induced
four-cycle.

\subsection{Proof Overview}

Fix the first $i-1$ samples. Replacing $X=X_i$ by $S_i$ leaves the parts
$\mathcal Q=\{S_1,\ldots,S_{i-1},X_{i+1},\ldots,X_K\}$ and their union $Y$
unchanged. As the four-clique example in Section~\ref{sec:sampling} illustrates,
we must consider edits inside $Y$ together with edits between $X$ and $Y$.

Consider a possible repaired graph $R$ on $Y$. We would like each $x\in X$
to choose its \emph{neighborhood} $B_x$ in $R$ to minimize its own edit cost.
Two individually valid choices can conflict. If $u,v$ are adjacent in $R$
and $x,x'$ choose $\{u\},\{v\}$, respectively, then $x,u,v,x'$ induce a four-cycle.

We therefore choose $R$ together with a family of \emph{allowed neighborhoods}
in $R$. Any assignment of neighborhoods from this family to the vertices
of a new clique must give an \cfree{} graph. Each vertex can then
minimize its cost independently. For a fixed choice of $R$ and family,
sampling simply replaces the average minimum cost over $X$ by a sample average.

The best choice may depend on the sample. We describe families that
suffice to approximate every optimal repair. Section~\ref{sec:effect} bounds
the largest underestimate of the average over these families.

For an optimal repair before or after sampling, let $F$ be the resulting
\cfree{} graph and $S$ its $i$th part ($X_i$ before sampling, $S_i$ afterwards).
Since we edit only between parts, $S$ remains a clique. The two graphs
$R=F[Y]$ may differ, but the same $\mathcal Q$ partitions both into $K-1$ cliques.

More generally, in Sections~\ref{sec:intersections} and~\ref{sec:strings} we take any \cfree{} graph
$F$, a nonempty clique $S$ in $F$, and a partition $\mathcal Q$ of $R=F[V(F)\setminus S]$
into at most $K$ cliques. We seek a family that works for any new clique $X$
and lets us recover the neighborhoods in $R$ of all $a\in S$ with few edits.

In the approach of Gishboliner and Shapira~\cite{GS}, each $B\in\mathcal Q$
gives a partition of $S$. Their \emph{common refinement} groups vertices
that lie together in every partition. With at most $r$ parts per partition, the upper bound on
the size of the refinement is $r^K$, exponential in $K$ for $r\ge 2$.

In fact, even in an \cfree{} graph, the vertices in $S$ can have $2^K$
distinct neighborhoods in $R$. Take $R$ to be an independent set of $K$ vertices
and let $S$ contain one vertex for each possible neighborhood in $R$.
An induced four-cycle would need two opposite vertices in $R$,
leaving two nonadjacent vertices in the clique $S$.

Yet $K$ bits suffice to specify any of these $2^K$ neighborhoods.
Write $N_v \coloneqq N_F(v)\cap S$ for the neighbors of $v\in V(R)$ in $S$.
In the example, each $a\in S$
uses one bit per $v$ to record whether $a\in N_v$. In general there
may be far more than $K$ distinct sets $N_v$. We will record membership
in just a few \emph{representatives} among the $N_v$. The number needed
is polynomial in $K$ and the reciprocal of the allowed error.

Section~\ref{sec:intersections} shows that to rule out new induced
four-cycles, it suffices to preserve the inclusions among the $N_v$
and at most $3K^3$ of their intersections. Section~\ref{sec:strings}
uses these intersections as representatives, adds others to approximate
$F$, and encodes each allowed neighborhood with one bit per representative.

\subsection{Which Intersections Must Be Preserved?}\label{sec:intersections}

To see which intersections matter, we first characterize when attaching
a clique $S$ to $R$ creates an induced four-cycle.
Write $x\adj y$ if $x=y$ or
$x$ and $y$ are adjacent, and $x\miss y$ if they are distinct and nonadjacent.
Suppose we start with an \cfree{} graph $R$, add a clique $S$, and join
each $v\in V(R)$ to the vertices of $N_v\subseteq S$. The resulting graph is
\cfree{} if and only if the following conditions hold for all $u,v,w\in V(R)$.
\begin{align}
 u\adj v &\quad\Longrightarrow\quad
        N_u\subseteq N_v\ \text{or}\ N_v\subseteq N_u, \label{eq:order}\\
 u\adj v\adj w,\quad u\miss w &\quad\Longrightarrow\quad
        N_u\cap N_w\subseteq N_v . \label{eq:meet}
\end{align}
Indeed, an induced four-cycle meets $S$ in at most two vertices, since
any three vertices in $S$ form a triangle. If it meets $S$ in two vertices,
they must be consecutive on the cycle. Writing the cycle as $a,u,v,b$ with
$a,b\in S$, the missing diagonals give $a\in N_u\setminus N_v$ and
$b\in N_v\setminus N_u$. This is precisely a violation of~\eqref{eq:order}.
If only $a$ lies in $S$, the remaining vertices form an induced path $u,v,w$
in $R$, and $a\in(N_u\cap N_w)\setminus N_v$. This is a violation of~\eqref{eq:meet}.
Conversely, either violation gives the indicated cycle.

When replacing $S$ by $X$, suppose we respect inclusions. That is, if
$N_u\subseteq N_v$, every $x\in X$ adjacent to $u$ is also adjacent to $v$.
Then~\eqref{eq:order} holds automatically. Even~\eqref{eq:meet} follows if
$N_u\subseteq N_v$ or $N_w\subseteq N_v$. By~\eqref{eq:order}, the only
paths $u,v,w$ still to consider satisfy
\begin{equation}\label{eq:strict}
             N_v\subsetneq N_u,\qquad N_v\subsetneq N_w .
\end{equation}
In $F$,~\eqref{eq:strict} gives $N_v\subseteq N_u\cap N_w$, and~\eqref{eq:meet}
gives $N_u\cap N_w\subseteq N_v$. Thus $N_v=N_u\cap N_w$, and neither
$N_u$ nor $N_w$ contains the other.
We would like to keep every such intersection as a representative.
Although there may be many paths, the next lemma shows that at most
$3K^2$ distinct intersections arise per part, hence at most $3K^3$ in all.

\begin{lemma}\label{lem:intersections}
For each $B\in\mathcal Q$, at most $3K^2$ distinct sets
$N_b$ occur at middle vertices $b\in B$ of induced paths $u,b,w$ satisfying~\eqref{eq:strict}.
\end{lemma}

\begin{proof}
Fix $B\in\mathcal Q$. For each distinct set $N_b\subseteq S$ in the
statement, choose one such path in $R$ with middle vertex $b\in B$.

Since $B$ is a clique, the sets $N_b$ for $b\in B$ are nested by~\eqref{eq:order}.
Index the chosen paths $(u_i,b_i,w_i)$, $1\le i\le s$, so that
$N_{b_1}\subsetneq\cdots\subsetneq N_{b_s}$.
The nesting lets us orient each path so that $u_i$ is nonadjacent to
every earlier $b_h$. Indeed, for $i>1$, the two endpoints cannot both be adjacent to $b_{i-1}$, since then
\eqref{eq:meet} would give $N_{b_i}=N_{u_i}\cap N_{w_i}\subseteq N_{b_{i-1}}$.
Choose the order of the endpoints so that $u_i\miss b_{i-1}$.
In fact,
\begin{equation}\label{eq:avoid}
                         u_i\miss b_h \qquad(h<i).
\end{equation}
If $u_i\adj b_h$ for some $h<i-1$, then~\eqref{eq:meet} applied to
$u_i,b_h,b_{i-1}$ gives $N_{b_{i-1}}=N_{u_i}\cap N_{b_{i-1}}\subseteq N_{b_h}$,
a contradiction. Order the endpoints of the first path arbitrarily.

Group the oriented paths by the ordered pair $(U,W)\in\mathcal Q^2$ with
$(u_i,b_i,w_i)\in U\times B\times W$.
To compare paths, we use the following fact for $x,x',y,y'\in V(R)$, possibly repeated.
\begin{equation}\label{eq:cross}
 x\adj x',\quad y\adj y',\quad x\adj y,\quad x'\adj y'
       \quad\Longrightarrow\quad x\adj y'\ \text{or}\ x'\adj y .
\end{equation}
If both conclusions fail, $x,x',y',y$ are distinct and induce a four-cycle in $R$.

Fix a group $(U,W)$. We claim that for any three indices $i<j<k$ in this group,
\begin{equation}\label{eq:opposite}
                              w_i\miss b_j .
\end{equation}
Since $u_i,u_j\in U$ and $b_i,b_j\in B$, we have $u_i\adj u_j$ and $b_i\adj b_j$.
As $u_j\miss b_i$ by~\eqref{eq:avoid}, applying~\eqref{eq:cross} to $u_ib_i$ and $u_jb_j$
gives $u_i\adj b_j$. On the third path, $u_k\in U$ gives $u_k\adj u_i$,
whereas $u_k\miss b_j$ by~\eqref{eq:avoid}. Since $N_{b_j}\subseteq N_{b_k}\subseteq N_{u_k}$,
\eqref{eq:meet} on $b_j,u_i,u_k$ gives
\[
                 N_{b_j}= N_{b_j}\cap N_{u_k}\subseteq N_{u_i}.
\]
If $w_i\adj b_j$, then $N_{w_i}$ and $N_{b_j}$ are comparable by~\eqref{eq:order}.
If $N_{w_i}\subseteq N_{b_j}$, then $N_{w_i}\subseteq N_{u_i}$, contradicting
the incomparability of the endpoint sets of path $i$.
If $N_{b_j}\subseteq N_{w_i}$, then $N_{b_j}\subseteq N_{u_i}\cap N_{w_i}=N_{b_i}$,
contradicting $i<j$. This proves~\eqref{eq:opposite}.

Suppose the group contains four paths, relabeled $1,2,3,4$ in order.
By~\eqref{eq:opposite} on $1,2,3$ and $2,3,4$,
$w_1\miss b_2$ and $w_2\miss b_3$.
Since $w_1,w_2\in W$ and $b_1,b_2\in B$, the first nonedge forces
$w_2\adj b_1$ by~\eqref{eq:cross}.
Now $w_2\miss b_3$ lets us apply~\eqref{eq:meet} to $w_2,b_1,b_3$, giving
\[
          N_{b_2}\subseteq N_{w_2}\cap N_{b_3}\subseteq N_{b_1}.
\]
This contradiction leaves at most three paths in each of at most $K^2$ groups.
\end{proof}

\subsection{Specifying the Allowed Neighborhoods}\label{sec:strings}

For $a\in S$, the neighbors of $a$ in $R$ are exactly the vertices $v$
with $a\in N_v$. Which neighbors can we recover if we record membership
in only a few of the sets $N_v$? Let $\D$ be a family of representatives
among the $N_v$. For each $a\in S$ define $z_a\in\{0,1\}^{\D}$ by
$(z_a)_D=\ind_{\{a\in D\}}$. If $(z_a)_D=1$, then $a$ is adjacent to
every $v$ with $D\subseteq N_v$.

The same rule gives a candidate neighborhood for any string $z\in\{0,1\}^{\D}$,
even if $z$ is not the string of any vertex in $S$. Define
\[
  B(z)\coloneqq \{v\in V(R): D\subseteq N_v \text{ for some } D\in\D
                       \text{ with } z_D=1\}.
\]
To attach a new clique $X$ to $R$, assign each $x\in X$ a string $z_x$
and give it the neighborhood $B_x=B(z_x)$ in $R$.
How can we restrict the strings so that \emph{every} assignment of
allowed strings $z_x$ gives an \cfree{} graph?

The rule for $B(z)$ respects inclusions. To enforce~\eqref{eq:meet},
put $N_v=N_u\cap N_w$ in $\D$ for each induced path $u,v,w$ satisfying
\eqref{eq:strict}. This gives at most $3K^3$ sets by Lemma~\ref{lem:intersections}.
If $u,w\in B(z)$, then $z_D=z_E=1$ for some $D,E\in\D$ with $D\subseteq N_u$
and $E\subseteq N_w$. We require that whenever $z_D=z_E=1$, every
$D'\in\D$ containing $D\cap E$ has $z_{D'}=1$. Since $D\cap E\subseteq N_v$,
this forces $z_{N_v}=1$ and hence $v\in B(z)$.

For $X=S$, each $z_a$ satisfies this requirement and $B(z_a)$ contains
only neighbors of $a$. To limit deletions, we add representatives by
size. By nesting within each part, for any $0<\delta<1$ we can ensure
that each $N_v$ contains a representative $D_v$ with
$|N_v\setminus D_v|\le\delta|S|$. Then $v$ retains all its edges to $D_v$.

Since every assignment of allowed strings works, in Section~\ref{sec:estimation}
we can minimize the edit cost separately for each $x\in X$.
To compare costs on the sample and the full clique, we use a common
string length $L\ge|\D|$. Index the representatives by distinct elements of
$[L]\coloneqq\{1,\ldots,L\}$ and set unused bits to zero.
Let $c(v)\subseteq[L]$ index the representatives contained in $N_v$.
Then $v\in B(z)$ exactly when $f(z,c(v))=1$, where
$f:\{0,1\}^L\times 2^{[L]}\to\{0,1\}$ is given by
\[
                  f(z,C) \coloneqq \max_{i\in C} z_i,\qquad f(z,\varnothing) \coloneqq 0 .
\]
Let $\cP_L$ consist of the sets $P\subseteq\{0,1\}^L$ defined by constraints of the forms
\[
       z_i=0\quad (i\in[L]),\qquad
       z_i z_j\le z_k \quad (i,j,k\in[L]).
\]
The first constraint disables an unused bit. The second forces bit $k$
to be one when bits $i$ and $j$ are both one. Every $P\in\cP_L$ contains
the zero string. Since $P$ may depend on the sample, we need a bound
on the number of choices for $P$. One bit per possible constraint suffices, so
\begin{equation}\label{eq:tables}
                \log|\cP_L|\le (L+L^3)\log 2 .
\end{equation}
All logarithms are natural.

\Needspace{14\baselineskip}
The following lemma shows that $O(K^3+K/\delta)$ bits suffice to specify each allowed neighborhood.

\begin{lemma}[Allowed neighborhoods for a clique]\label{lem:replace}
Suppose $F$ is \cfree{}, $S$ is a nonempty clique in $F$, and
$R \coloneqq F[V(F)\setminus S]$ has a clique partition $\mathcal Q$ with $|\mathcal Q|\le K$.
For $0<\delta<1$, put
\[
              L \coloneqq \left\lceil 3K^3+K(1+1/\delta)\right\rceil .
\]
There are a set $P\in\cP_L$ and a map $c:V(R)\to 2^{[L]}$ with the following properties.
\begin{enumerate}
\item For any new clique $X$ disjoint from $R$ and every choice of $z_x\in P$
for $x\in X$, joining $x$ to $v\in V(R)$ precisely when $f(z_x,c(v))=1$
gives an \cfree{} graph on $X\cup V(R)$.
\item For $X=S$ there is a choice of strings that recovers $F$ up to deletions
of at most $\delta |S|$ edges from each $v\in V(R)$ to $S$.
\end{enumerate}
\end{lemma}

\begin{proof}
As above, start $\D$ with all sets $N_v=N_u\cap N_w$ from induced paths
$u,v,w$ satisfying~\eqref{eq:strict}. By Lemma~\ref{lem:intersections},
there are at most $3K^3$ such sets.
To complete $\D$, group the vertices $v$ in each part of $\mathcal Q$ by
$\lfloor |N_v|/(\delta |S|)\rfloor$. From each nonempty group add to $\D$ a set
$N_v$ of minimum size. Thus $|\D|\le 3K^3+K(1+1/\delta)\le L$.
Index the distinct members of $\D$ by distinct elements of $[L]$.
We use a member $D\in\D$ also to denote its index, and set
\[
                     c(v) \coloneqq \{D\in\D:D\subseteq N_v\}.
\]
Set the unused bits to zero. To enforce the rule for intersections, impose
the following implication for every $D,E,B\in\D$.
\begin{equation}\label{eq:implication}
                D\cap E\subseteq B\quad\Longrightarrow\quad z_Dz_E\le z_B .
\end{equation}
Let $P$ be the set of strings satisfying all these constraints.
For instance, if $D$ and $E$ are disjoint, then $z_D=z_E=1$ forces
$z_B=1$ for every $B\in\D$, since $\varnothing\subseteq B$.

To prove the first assertion, observe that $N_u\subseteq N_v$ gives $c(u)\subseteq c(v)$.
Thus every inclusion of neighborhoods in $S$ persists for the new neighborhoods in $X$.
It remains to check~\eqref{eq:meet} for a path $u,v,w$ satisfying~\eqref{eq:strict}.
If $x\in X$ is adjacent to both endpoints, then $(z_x)_D=(z_x)_E=1$
for some $D\in c(u)$ and $E\in c(w)$. We have
\[
                 D\cap E\subseteq N_u\cap N_w=N_v\in\D .
\]
By~\eqref{eq:implication}, $(z_x)_{N_v}=1$, so $x$ is adjacent to $v$.

For the second assertion, assign each $a\in S$ the string $z_a$ with
$(z_a)_D \coloneqq \ind_{\{a\in D\}}$ for $D\in\D$. This satisfies~\eqref{eq:implication}
because $a\in D\cap E$ and $D\cap E\subseteq B$ imply $a\in B$.
Fix $v\in V(R)$. If $f(z_a,c(v))=1$, then $(z_a)_D=1$ for some $D\in c(v)$.
Thus $a\in D\subseteq N_v$, so no edge is added.
Let $D_v$ be the representative for the group containing $v$.
By nesting, $D_v\subseteq N_v$, so $D_v\in c(v)$.
For every $a\in D_v$, we have $(z_a)_{D_v}=1$, so $f(z_a,c(v))=1$ and the edge $av$ remains.
Only edges from $v$ to $N_v\setminus D_v$ can be lost, and
$|N_v\setminus D_v|\le\delta|S|$ by the grouping.
\end{proof}

\Needspace{12\baselineskip}
\section{Bounding the Effect of Sampling}\label{sec:effect}

We now prove Lemma~\ref{lem:sampling}. For each pair $(P,c)$ from
Lemma~\ref{lem:replace}, we compare the average minimum edit cost per
vertex over $X=X_i$ and over the sample $\rv{S}=\rv{S}_i$.
The pairs between $X$ and the other parts have total weight $w_i(1-w_i)$,
so a drop of $O(\delta)$ in the average saves only $O(\delta w_i)$
in repair cost. We must bound the expected drop even when we choose
$(P,c)$ after seeing the sample.

\subsection{Estimating the Minimum Edit Cost per Vertex}\label{sec:estimation}

Let $Y$ be the set of vertices outside $X$ and $M:X\times Y\to\{0,1\}$ the
unedited adjacency matrix. To account for vertex weights, we allow
arbitrary distributions on the finite sets $X$ and $Y$.
With $f$ and $\cP_L$ as in Section~\ref{sec:strings}, fix $P\in\cP_L$ and
$c:Y\to 2^{[L]}$. Every $x\in X$ can choose its neighborhood in $Y$
from the same family
\[
  \{B(z):z\in P\},\qquad B(z)\coloneqq\{y\in Y:f(z,c(y))=1\}.
\]
The choice of $z$ may depend on $x$. Define $g_{P,c}:X\to[0,1]$ so that
$g_{P,c}(x)$ is the minimum weighted fraction of pairs $(x,y)$ we must
edit to give $x$ one of these neighborhoods. Thus
\begin{equation}\label{eq:loss}
         g_{P,c}(x) \coloneqq \min_{z\in P}
              \Pr_{\rv{y}\sim Y}\bigl[M(x,\rv{y})\ne f(z,c(\rv{y}))\bigr].
\end{equation}
For $g:X\to[0,1]$, write
$\mu_X g \coloneqq \E_{\rv{x}\sim X}g(\rv{x})$ and
$\mu_{\rv{S}} g \coloneqq m^{-1}\sum_{j=1}^m g(\rv{x}_j)$ for a random sample
$\rv{S} \coloneqq (\rv{x}_1,\ldots,\rv{x}_m)$ from $X$.

For any $P,c$ chosen before we draw $\rv{S}$, the sample mean $\mu_{\rv{S}} g_{P,c}$
is an unbiased estimate of $\mu_X g_{P,c}$. A repair chosen \emph{after}
seeing the realization $S$, however, may favor $P,c$ for which $\mu_S g_{P,c}$ is unusually
small. We therefore bound the expected \emph{largest} underestimate over all $P,c$.

A direct union bound would depend on the size of the graph. Indeed,
$L+L^3$ bits suffice to specify $P$ by~\eqref{eq:tables}, but writing down
$c$ takes $L|Y|$ bits. We circumvent this dependence by estimating the minimum
in~\eqref{eq:loss} on an independent sample of $r$ vertices from $Y$.
Now only $r$ values of $c$ matter. The following lemma gives a bound
independent of $|Y|$. The first term accounts for
estimating the minimum and the second for drawing $\rv{S}$.

\begin{lemma}\label{lem:uniform}
Let $L,m,r$ be positive integers and let $\rv{S}$ consist of $m$ independent draws from $X$.
Then
\[
 \E_{\rv{S}}\sup_{P,c}\bigl(\mu_X g_{P,c}-\mu_{\rv{S}} g_{P,c}\bigr)
 \ \le\
 \sqrt{\frac{L\log 2}{2r}}+
 \sqrt{\frac{\log|\cP_L|+rL\log 2}{2m}} .
\]
\end{lemma}

\begin{proof}
We use the following consequence of Hoeffding's lemma twice, first for
the choice of a string and then for the choice of $P,c$.
Evaluate $b$ functions with values in $[0,1]$ on the same $t$ independent
draws from a common distribution. The expected maximum, over these functions,
of the true mean minus the sample mean is at most $\sqrt{\log b/(2t)}$.
Indeed, each difference has exponential moment at most $\exp(\lambda^2/(8t))$
at $\lambda>0$. Bounding the exponential of the maximum by the sum of the
exponentials and applying Jensen's inequality gives $(\log b)/\lambda+\lambda/(8t)$
as an upper bound on the expected maximum. Take the infimum over $\lambda>0$.

Independently of $\rv{S}$, take $r$ independent draws
$\rv{U} \coloneqq (\rv{y}_1,\ldots,\rv{y}_r)$ from $Y$.
For a realization $U$, write $g^U_{P,c}$ for the function obtained by replacing the probability
in~\eqref{eq:loss} by the fraction of disagreements on $U$.
Minimizing on $\rv{U}$ can bias the estimate downwards, but we can bound the
bias for each $P,c,x$.
\begin{equation}\label{eq:bias}
        \E_{\rv{U}} g^{\rv{U}}_{P,c}(x) \ \le\ g_{P,c}(x)\
        \le\ \E_{\rv{U}} g^{\rv{U}}_{P,c}(x)+\sqrt{L\log 2/(2r)} .
\end{equation}
For the left inequality, a string attaining $g_{P,c}(x)$ has expected
disagreement rate $g_{P,c}(x)$ on $\rv{U}$. Minimizing can only lower the rate.
For the right inequality, fix $U$ and subtract each string's disagreement rate on $U$
from its true disagreement probability. The largest difference over $z\in P$
is at least $g_{P,c}(x)-g^U_{P,c}(x)$, as we see by taking a minimizer on $U$.
Apply the bound on the expected maximum with $b=|P|\le 2^L$ and $t=r$.

Crucially, no single $U$ needs to estimate all the minima accurately.
For each realization $S$, average the upper bound on $g_{P,c}(x)$ in~\eqref{eq:bias}
over $X$ and the lower bound over $S$. Now take the supremum over $P,c$.
Moving the supremum inside the expectation over $\rv{U}$ can only increase
the upper bound, so
\[
 \sup_{P,c}(\mu_X-\mu_S)g_{P,c}
 \ \le\ \sqrt{\frac{L\log 2}{2r}}+
       \E_{\rv{U}}\sup_{P,c}(\mu_X-\mu_S)g^{\rv{U}}_{P,c}.
\]
For fixed $U=(y_1,\ldots,y_r)$, the choices of $P$ and $c(y_1),\ldots,c(y_r)$
yield at most $|\cP_L|2^{rL}$ functions $g^U_{P,c}$, regardless of $|Y|$.
Since $\rv{S}$ and $\rv{U}$ are independent, we can apply the bound on the
expected maximum over $\rv{S}$ with $t=m$ and then average over $\rv{U}$.
\end{proof}

A related sampling question arises in \emph{free games}. Fix $P$.
Two players receive independent uniform questions $\rv{x}\in X$ and
$\rv{y}\in Y$, respectively. On questions $x,y$, they answer
$z\in P$ and $C\subseteq[L]$ without communicating. They win if $f(z,C)=M(x,y)$.
If the second player uses strategy $c$, then $g_{P,c}(x)$ in~\eqref{eq:loss}
is the first player's minimum probability of losing given $x$.
Aaronson, Impagliazzo, and Moshkovitz~\cite[Theorem~38]{AIM}
bound the expected increase in the optimal winning probability upon restricting
one player's questions to a random subset. In our application, we compare
the average minimum edit costs $\mu_X g_{P,c}$ and $\mu_S g_{P,c}$ using
the same set of strings $P$ and the same strategy $c$ for both averages.
Since we may choose $(P,c)$ after seeing $S$, Lemma~\ref{lem:uniform}
takes the supremum of $\mu_X g_{P,c}-\mu_S g_{P,c}$ over $P,c$ before
averaging over $\rv{S}$.

\subsection{Comparing the Two Optima}\label{sec:comparison}

\begin{proof}[Proof of Lemma~\ref{lem:sampling}]
If $K=1$, both costs are zero. Otherwise fix $i$ and condition on
$\rv{S}_1,\ldots,\rv{S}_{i-1}$. This fixes the parts
$\mathcal Q=\{S_1,\ldots,S_{i-1},X_{i+1},\ldots,X_K\}$, their union $Y$,
and the unedited adjacency matrix $M$ between $X=X_i$ and $Y$.
The sample $\rv{S}=\rv{S}_i$ still consists of independent uniform draws
from $X$. Normalize the weights on $Y$ to sum to one in~\eqref{eq:loss}.
Write $a=w_i(1-w_i)$ for the total weight of the pairs across the cut.

For a realization $S$, let $F$ be the graph obtained by an optimal repair
of cost $\opt_i$ on $S\cup Y$, and put $R=F[Y]$. Since we edit only
between parts, $S$ is a clique in $F$ and $\mathcal Q$ partitions $R$
into $K-1$ cliques. Apply Lemma~\ref{lem:replace} to $F$ with clique $S$
to obtain $P\in\cP_L$ and $c:Y\to 2^{[L]}$, where $L$ depends only on
$K$ and $\delta$. Write $b(R)$ for the cost of the edits inside $Y$
with the original weights.

By part~(2), some assignment of strings in $P$ to $S$ recovers $F$ up to
$\delta|S|$ edge deletions from each $y\in Y$ to $S$. Each vertex of $S$
has weight $w_i/|S|$, so these deletions cost at most
$\delta w_i(1-w_i)=a\delta$. Choosing a minimizing string in~\eqref{eq:loss}
for each vertex of $S$ can only lower the cost. For the same $R,P,c$,
part~(1) lets us choose a minimizing string for each vertex of $X$
and obtain a valid repair on $X\cup Y$. Consequently,
\[
 b(R)+a\,\mu_S g_{P,c}\le \opt_i+a\delta,\qquad
 \opt_{i-1}\le b(R)+a\,\mu_X g_{P,c}.
\]
Combining these inequalities cancels $b(R)$. Since $P,c$ may depend on $S$, we bound the
difference of the two averages by its supremum over $P,c$, giving
\begin{equation}\label{eq:step}
 \opt_{i-1}-\opt_i
 \le a\left(\delta+\sup_{P,c}(\mu_X-\mu_S)g_{P,c}\right).
\end{equation}

It remains to bound the expected supremum in~\eqref{eq:step} by $O(\delta)$.
Increasing $r$ decreases the first term in Lemma~\ref{lem:uniform} but
increases the second as more values of $c$ must be specified.
Since $K\le 100\delta^{-2}$, we have $L=O(\delta^{-6})$.
Taking $r=\lceil\delta^{-11}\rceil$ gives, by~\eqref{eq:tables},
$\log|\cP_L|+rL\log 2=O(\delta^{-18})$.
With $m=\lceil\delta^{-20}\rceil$, the two terms are
$O(\delta^{5/2})$ and $O(\delta)$. Since $a\le w_i$, the conditional
expected drop is $O(\delta w_i)$. Averaging over the earlier samples
proves the lemma.
\end{proof}

\end{document}